%% file: manuscript.tex
\documentclass[pdflatex,sn-mathphys-ay]{sn-jnl}

\usepackage[T1]{fontenc}
\usepackage{lmodern}
\usepackage{graphicx}%
\usepackage{multirow}%
\usepackage{amsmath,amssymb,amsfonts}%
\usepackage{amsthm}%
\usepackage{mathrsfs}%
\usepackage[title]{appendix}%
\usepackage{xcolor}%
\usepackage{textcomp}%
\usepackage{manyfoot}%
\usepackage{booktabs}%
\usepackage{listings}%
\usepackage{tikz}
\usetikzlibrary{positioning, arrows.meta, fit, shapes.geometric}

\lstdefinestyle{rcode}{
  language=R,
  basicstyle=\ttfamily\footnotesize,
  keywordstyle=\color{blue!60!black},
  commentstyle=\color{green!40!black},
  stringstyle=\color{red!60!black},
  showstringspaces=false,
  breaklines=true,
  columns=fullflexible,
  keepspaces=true,
  frame=leftline,
  framerule=0.6pt,
  rulecolor=\color{gray!60},
  xleftmargin=1.2em,
  aboveskip=0.6\baselineskip,
  belowskip=0.6\baselineskip,
  literate={<-}{{$\leftarrow$}}1 {|>}{{$|\!\!>$}}2
}
\lstdefinestyle{rout}{
  basicstyle=\ttfamily\scriptsize\color{black!75},
  breaklines=true,
  columns=fullflexible,
  keepspaces=true,
  frame=none,
  backgroundcolor=\color{gray!8},
  xleftmargin=1.2em,
  aboveskip=0.3\baselineskip,
  belowskip=0.6\baselineskip
}
\lstnewenvironment{rcode}{\lstset{style=rcode}}{}
\lstnewenvironment{rout}{\lstset{style=rout}}{}
\newcommand{\pkg}[1]{\textbf{#1}}
\newcommand{\code}[1]{\texttt{#1}}

\input{versions}

\begin{document}

\title[Spatial Data Objects in R]{Spatial Data Objects in R: Structure, Properties, Pitfalls, and the Path to Statistical Modeling}

\author*[1]{\fnm{Arnab} \sur{Hazra}}\email{ahazra@iitk.ac.in}

\affil*[1]{\orgdiv{Department of Statistics and Data Science}, \orgname{Indian Institute of Technology Kanpur}, \orgaddress{\city{Kanpur}, \postcode{208016}, \state{Uttar Pradesh}, \country{India}}}

\abstract{Analysts who meet spatial data in R for the first time are faced with objects that carry far more than numbers: geometries with validity rules, coordinate reference systems with datums and axis conventions, grids with origins and resolutions, and attributes whose meaning depends on the support they refer to. Many statistical errors in applied spatial work arise from these properties rather than from the models fitted afterward. This article gives an in-depth, current (late 2026) treatment of the three object families that now form the core of the R spatial ecosystem: simple features in \pkg{sf}, \code{SpatRaster}, and \code{SpatVector} objects in \pkg{terra}, and data cubes in \pkg{stars}. We describe how each object is built, which properties it records, and how these properties change under common operations, and we summarize the retirement of \pkg{rgdal}, \pkg{rgeos}, and \pkg{maptools}, and the current status of \pkg{sp} and \pkg{raster}. Reproducible examples, using only data shipped with the packages, illustrate frequent difficulties: missing or wrong coordinate reference systems, mismatched layers, swapped axes, planar versus spherical geometry, invalid geometries and topology, attribute--geometry relationships, raster reprojection and raster--vector operations, file-format limits, and data that do not fit in memory. Two case studies show how correctly prepared objects feed into areal and geostatistical models, namely a Poisson model with an intrinsic conditional autoregressive effect and universal kriging with spatially blocked cross-validation.}



\maketitle

\section{Introduction}\label{sec:intro}

Spatial information plays a central role in numerous scientific investigations where the geographical location of an observation is as important as the measured variable itself. Examples include measurements of air pollution collected at monitoring stations, satellite-derived estimates of land surface temperature, distributions of wildlife species, disease incidence recorded across administrative regions, and road networks that describe transportation systems. Unlike ordinary statistical data, spatial observations are associated with geographical locations that often induce complex dependence structures requiring specialized methods for visualization, storage, and statistical analysis \citep{Cressie1993, DiggleRibeiro2007, CressieWikle2011, Banerjee2015}.

From a spatial statistics perspective, successful analysis typically involves several stages. Raw spatial datasets must first be imported into R \citep{RCore2026}, checked for consistency, projected into an appropriate coordinate reference system, visualized to identify data quality issues, and transformed into forms suitable for statistical modeling. These preprocessing steps are often considerably more time-consuming than the analysis itself \citep{Lovelace2025, PebesmaBivand2023} and, more importantly, are where many silent errors originate. A distance computed in degrees, a polygon whose boundary crosses itself, a land-cover map that was interpolated bilinearly, or a county-level count that was assigned to a centroid can all produce estimates that look reasonable and are wrong. In our own applied work on spatial extremes, wildfires, sea surface temperatures, and disaggregation of areal data \citep{hazra2018semiparametric, hazra2019spatio, hazra2021estimating, cisneros2023combined, cisneros2024spatial, hazra2025efficient, hazra2025exploring, pakrashi2025approximate}, a large share of the effort went into exactly these steps.

The R spatial ecosystem has changed substantially in recent years. The \pkg{sp} classes \citep{Pebesma2005, Bivand2013}, together with \pkg{rgdal}, \pkg{rgeos}, and \pkg{raster}, formed the foundation of spatial computing in R for more than a decade. Since then, \pkg{sf} \citep{Pebesma2018} has implemented the Open Geospatial Consortium (OGC) simple features standard \citep{Herring2011}, \pkg{terra} \citep{terra2026} has replaced \pkg{raster}, and \pkg{stars} \citep{stars2026} has introduced spatiotemporal data cubes. In October 2023, \pkg{rgdal}, \pkg{rgeos}, and \pkg{maptools} were retired from CRAN \citep{Bivand2023rgdal, Bivand2023rgeos, PebesmaBivand2023}. Much tutorial material in circulation still predates these changes.

Existing books such as \citet{Bivand2013}, \citet{PebesmaBivand2023}, and \citet{Lovelace2025} give comprehensive treatments of spatial analysis and geocomputation. The aim of the present article is narrower and, we hope, complementary. We concentrate on the \emph{objects}: what an \code{sf}, \code{SpatRaster}, or \code{stars} object contains, which of its properties matter for statistical analysis, how those properties behave under common operations, and which mistakes are most frequently made when users first encounter them. Every claim about software behavior is backed by code that can be run, and the companion script produces every output reproduced in the text (see the Code availability statement). The material is intended as a foundation for exploratory spatial data analysis, variogram estimation, kriging, spatial regression, and Bayesian hierarchical spatial models.

The remainder of the paper is organized as follows. Section~\ref{sec:ecosystem} reviews the current state of the R spatial ecosystem. Section~\ref{sec:objects} describes vector, raster, and data cube objects in detail. Section~\ref{sec:crs} treats coordinate reference systems and the distinction between planar and spherical geometry. Section~\ref{sec:validity} discusses geometric validity and topology, and Section~\ref{sec:agr} discusses the relationship between attributes and geometries. Section~\ref{sec:pitfalls} collects worked examples of common difficulties with raster--vector operations, file formats, and large data. Section~\ref{sec:models} shows how prepared objects are incorporated into areal and geostatistical models. Section~\ref{sec:conclusion} concludes.

\section{The R spatial ecosystem in 2026}\label{sec:ecosystem}

\subsection{From sp to sf, terra, and stars}

The \pkg{sp} package \citep{Pebesma2005} introduced S4 classes such as \code{SpatialPointsDataFrame} and \code{SpatialPolygonsDataFrame}. For many years it relied on \pkg{rgdal} for input/output and coordinate transformation, on \pkg{rgeos} for geometric operations, and on \pkg{maptools} for conversions \citep{Bivand2013}. Raster data were handled by \pkg{raster}. Three developments made a redesign necessary. First, the OGC simple features standard \citep{Herring2011} became the common model for vector data in databases and GIS software, and \pkg{sp} did not represent it directly. Second, PROJ (version 6 and later) and GDAL (version 3 and later) moved from the legacy ``proj4string'' representation of coordinate reference systems to the WKT2 standard and to transformation pipelines, which required substantial changes in all packages that link to them \citep{Bivand2021}. Third, the maintainers of the legacy packages were retiring.

As a result, \pkg{rgdal} \citep{Bivand2023rgdal}, \pkg{rgeos} \citep{Bivand2023rgeos}, and \pkg{maptools} were archived on CRAN in October 2023, after a transition period during which dependent packages were migrated. The \pkg{sp} package remains on CRAN and is maintained, but it is not developed further; since version 2.0 (June 2023) it no longer calls the retired packages, and reading, writing, and transforming \pkg{sp} objects now goes through \pkg{sf} or \pkg{terra}. The \pkg{raster} package is likewise still available, but it has been superseded by \pkg{terra}, written by the same author, which is faster, has a simpler interface, and is actively developed \citep{terra2026}. New code should use \pkg{sf} for vector data, \pkg{terra} for raster data (and, when convenient, for vector data), and \pkg{stars} for arrays with more than two dimensions or with irregular grids. Legacy code that uses \pkg{sp} classes can still be run, because conversions in both directions are available (Section~\ref{sec:convert}).

\subsection{System libraries}

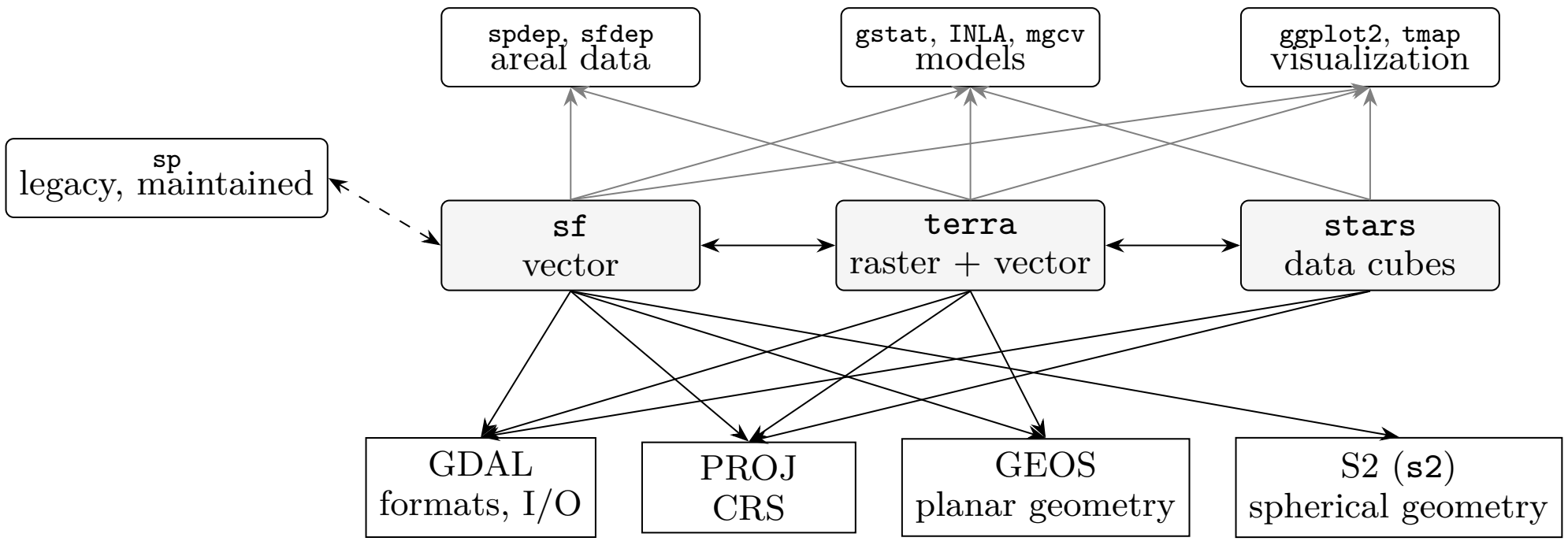
\begin{figure}[t]
\centering
\resizebox{\textwidth}{!}{%
\begin{tikzpicture}[
  >=Stealth, font=\small,
  pkg/.style={draw, rounded corners=2pt, minimum width=2.3cm, minimum height=8mm, align=center, fill=gray!8},
  lib/.style={draw, minimum width=1.9cm, minimum height=7mm, align=center},
  use/.style={draw, rounded corners=2pt, minimum width=2.3cm, minimum height=7mm, align=center, font=\footnotesize}
]
\node[pkg] (sf) {\texttt{sf}\\[-1pt]\scriptsize vector};
\node[pkg, right=12mm of sf] (terra) {\texttt{terra}\\[-1pt]\scriptsize raster + vector};
\node[pkg, right=12mm of terra] (stars) {\texttt{stars}\\[-1pt]\scriptsize data cubes};
\node[lib, below=13mm of sf, xshift=-8mm] (gdal) {GDAL\\[-1pt]\scriptsize formats, I/O};
\node[lib, right=4mm of gdal] (proj) {PROJ\\[-1pt]\scriptsize CRS};
\node[lib, right=4mm of proj] (geos) {GEOS\\[-1pt]\scriptsize planar geometry};
\node[lib, right=4mm of geos] (s2) {S2 (\texttt{s2})\\[-1pt]\scriptsize spherical geometry};
\node[use, above=10mm of sf] (u1) {\texttt{spdep}, \texttt{sfdep}\\[-1pt]\scriptsize areal data};
\node[use, above=10mm of terra] (u2) {\texttt{gstat}, \texttt{INLA}, \texttt{mgcv}\\[-1pt]\scriptsize models};
\node[use, above=10mm of stars] (u3) {\texttt{ggplot2}, \texttt{tmap}\\[-1pt]\scriptsize visualization};
\node[use, left=10mm of sf, yshift=6mm] (sp) {\texttt{sp}\\[-1pt]\scriptsize legacy, maintained};
\foreach \p in {sf,terra,stars} {\draw[->] (\p.south) -- (gdal.north); \draw[->] (\p.south) -- (proj.north);}
\draw[->] (sf.south) -- (geos.north); \draw[->] (terra.south) -- (geos.north);
\draw[->] (sf.south) -- (s2.north);
\draw[<->] (sf) -- (terra); \draw[<->] (terra) -- (stars);
\draw[<->, dashed] (sp.east) -- (sf.west);
\foreach \u in {u1,u2,u3} {\draw[->, gray] (sf.north) -- (\u.south); \draw[->, gray] (terra.north) -- (\u.south);}
\draw[->, gray] (stars.north) -- (u2.south); \draw[->, gray] (stars.north) -- (u3.south);
\end{tikzpicture}}
\caption{The current R spatial ecosystem. The three core packages exchange objects directly (double-headed arrows) and rely on four system libraries (shown at the bottom). Modeling and visualization packages (top) consume their objects. \pkg{sp} objects are converted through \pkg{sf} (dashed).}
\label{fig:ecosystem}
\end{figure}

None of the three packages implements geodesy or computational geometry from scratch. They link to four external libraries (Figure~\ref{fig:ecosystem}): GDAL for reading and writing more than two hundred raster and vector formats; PROJ for coordinate reference systems and transformations; GEOS for planar geometric predicates and operations; and Google's S2 library, through the \pkg{s2} package \citep{s22026}, for geometric operations on the sphere. Because results can depend on the versions of these libraries, reproducible work should report them. In \pkg{sf} this is done by \code{sf\_extSoftVersion()}, and the outputs in this paper were produced with the versions listed in Appendix~\ref{app:session}.

Table~\ref{tab:classes} lists the main classes, the operations they are best suited for, and the packages that consume them. All examples below use data that are installed with \pkg{sf}, \pkg{terra}, \pkg{stars}, and \pkg{sp}: the North Carolina sudden infant death syndrome (SIDS) data \citep{Cressie1993}, a digital elevation model and canton boundaries for Luxembourg, a monthly gridded precipitation and temperature product over the south-eastern United States for 1999, a Landsat~7 scene, and the Meuse heavy-metal data.

\begin{table}[t]
\caption{Core spatial object classes in the current R ecosystem.}\label{tab:classes}
\begin{tabular*}{\textwidth}{@{\extracolsep\fill}lllp{4.3cm}}
\toprule
Package & Class & Data model & Typical use \\
\midrule
\pkg{sf} & \code{sf}, \code{sfc}, \code{sfg} & vector (simple features) & points, lines, polygons with attributes; areal and point-referenced data \\
\pkg{terra} & \code{SpatRaster} & raster (one or more layers) & gridded covariates, remote sensing, map algebra, large rasters on disk \\
\pkg{terra} & \code{SpatVector} & vector & fast vector operations alongside rasters \\
\pkg{stars} & \code{stars}, \code{stars\_proxy} & $n$-dimensional arrays & space--time cubes, NetCDF, irregular or curvilinear grids, vector data cubes \\
\pkg{sp} & \code{Spatial*} & vector and grid & legacy code only \\
\botrule
\end{tabular*}
\footnotetext{\code{Spatial*} denotes the family of \pkg{sp} classes such as \code{SpatialPoints}, \code{SpatialPointsDataFrame}, and \code{SpatialPolygonsDataFrame}.}
\end{table}

\section{Spatial data objects and their properties}\label{sec:objects}

Spatial phenomena are represented digitally using one of two fundamental data models: the \emph{vector model}, which represents discrete geometrical entities, and the \emph{raster model}, which represents space as a regular tessellation of cells \citep{Burrough2015, Longley2015}. Vector data are particularly suitable for objects with well-defined boundaries, such as roads, rivers, buildings, monitoring stations, and administrative regions. Raster data are more appropriate for continuous variables such as elevation, rainfall, temperature, vegetation indices, or satellite imagery. Data cubes generalize rasters to more dimensions, such as time or spectral band. We describe each in turn, with the emphasis on the properties that an R user must know.

\subsection{Vector data: simple features in sf}\label{sec:sf}

\paragraph{Geometry types and dimensions.} The simple features standard \citep{Herring2011} defines a hierarchy of geometry types. Seven of them account for nearly all data met in practice (Table~\ref{tab:geomtypes}); \pkg{sf} also supports curved types (\code{CIRCULARSTRING}, \code{CURVEPOLYGON}, and others), polyhedral surfaces, and triangulated irregular networks, giving 17 types in total plus the generic \code{GEOMETRY}. Each coordinate may have two, three, or four components: \code{XY}, \code{XYZ} (with elevation), \code{XYM} (with a measure, such as time or distance along a route), or \code{XYZM}. A geometry can also be \emph{empty}, which is the vector analog of a missing value and is produced, for example, by intersecting two disjoint polygons.

\begin{table}[t]
\caption{The seven most common simple feature geometry types.}\label{tab:geomtypes}
\begin{tabular*}{\textwidth}{@{\extracolsep\fill}llp{6.2cm}}
\toprule
Type & Dimension & Description and typical data \\
\midrule
\code{POINT} & 0 & a single location: station, event, sample \\
\code{MULTIPOINT} & 0 & a set of points belonging to one feature \\
\code{LINESTRING} & 1 & ordered vertices joined by straight segments: road, river reach, track \\
\code{MULTILINESTRING} & 1 & a set of linestrings: a river network, a road with branches \\
\code{POLYGON} & 2 & one closed exterior ring and zero or more interior rings (holes) \\
\code{MULTIPOLYGON} & 2 & a set of polygons: a country with islands, a county \\
\code{GEOMETRYCOLLECTION} & mixed & any combination of the above \\
\botrule
\end{tabular*}
\end{table}

\begin{figure}[t]
\centering
\begin{tikzpicture}[font=\footnotesize, >=Stealth,
  box/.style={draw, rounded corners=2pt, align=left, inner sep=4pt}]
\node[box, fill=gray!6, minimum width=11.4cm] (df) at (0,0) {%
\begin{tabular}{@{}l l l l l@{}}
\multicolumn{5}{@{}l}{\textbf{sf} \;(\code{data.frame} with attributes \code{sf\_column = "geom"}, \code{agr})}\\[2pt]
\code{NAME} & \code{BIR74} & \code{SID74} & \dots & \code{geom}\\
Ashe & 1091 & 1 & \dots & \code{MULTIPOLYGON (((-81.473 36.234, \dots}\\
Alleghany & 487 & 0 & \dots & \code{MULTIPOLYGON (((-81.24 36.3, \dots}\\
\dots & & & &
\end{tabular}};
\node[box, below left=7mm and -48mm of df, text width=4.9cm] (sfc) {\textbf{sfc} (\code{sfc\_MULTIPOLYGON}): list of geometries with attributes \code{crs} (WKT2), \code{bbox}, \code{precision}, \code{n\_empty}};
\node[box, right=6mm of sfc, text width=4.9cm] (sfg) {\textbf{sfg} (\code{XY}, \code{MULTIPOLYGON}): list of polygons; each polygon is a list of closed rings; each ring is a two-column coordinate matrix};
\draw[->] ([xshift=42mm]df.south) -- (sfc.north);
\draw[->] (sfc.east) -- (sfg.west);
\end{tikzpicture}
\caption{Structure of an \code{sf} object, illustrated with the North Carolina counties. Attributes live in ordinary columns; geometries live in one list-column of class \code{sfc}, whose elements are \code{sfg} objects.}
\label{fig:sfstructure}
\end{figure}
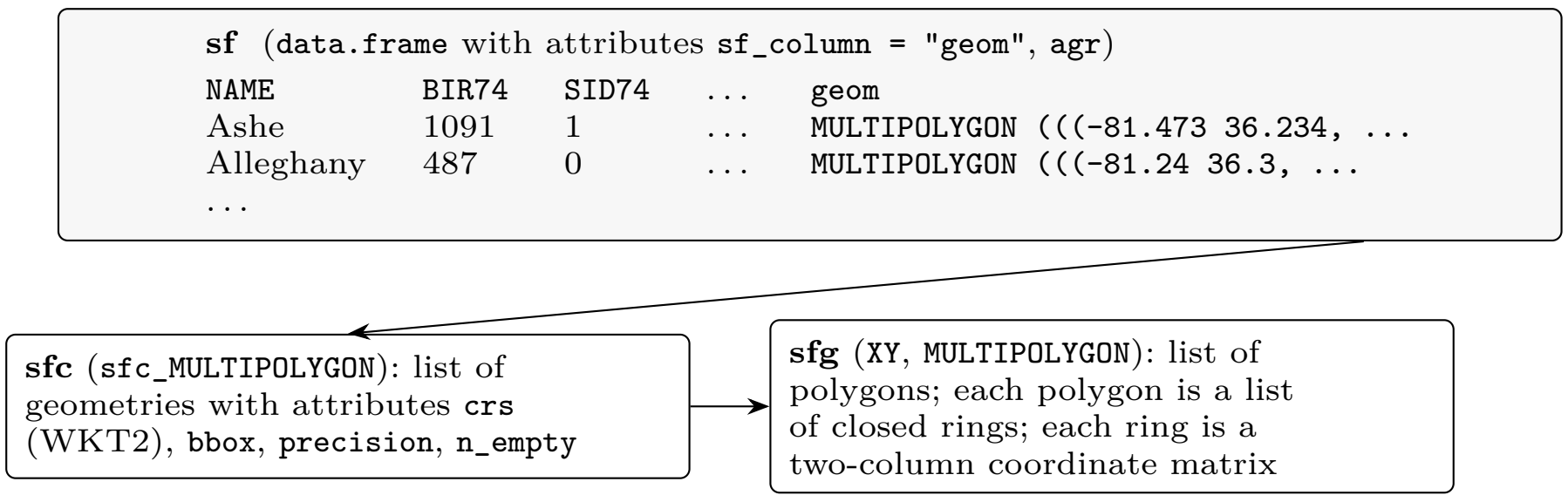

\paragraph{The sfg--sfc--sf hierarchy.} An \code{sf} object is built from three layers (Figure~\ref{fig:sfstructure}). A single geometry is an object of class \code{sfg}; internally it is a numeric vector (for a point), a matrix (for a linestring or multipoint), a list of matrices (for a polygon or multilinestring), or a list of lists of matrices (for a multipolygon). A list of geometries with a common coordinate reference system forms an \code{sfc} (simple feature column), which also stores the bounding box, the precision, and the number of empty geometries. Finally, an \code{sf} object is a \code{data.frame} (or tibble) in which one list-column is an \code{sfc}; the name of that column is stored in the attribute \code{sf\_column}, and a second attribute, \code{agr}, records how each attribute relates to its geometry (Section~\ref{sec:agr}). The following code constructs each layer explicitly.

\begin{rcode}
library(sf)
p    <- st_point(c(77.59, 12.97))                               # sfg
ls   <- st_linestring(rbind(c(77.59, 12.97), c(77.62, 12.99), c(77.66, 13.02)))
ring <- rbind(c(77.55, 12.95), c(77.68, 12.95), c(77.68, 13.05),
              c(77.55, 13.05), c(77.55, 12.95))                # closed ring
hole <- rbind(c(77.60, 12.98), c(77.60, 13.00), c(77.62, 13.00),
              c(77.62, 12.98), c(77.60, 12.98))
pol  <- st_polygon(list(ring, hole))                            # shell + hole
sfc  <- st_sfc(p, ls, pol, crs = "EPSG:4326")                   # sfc
obj  <- st_sf(name = c("gauge", "road", "park"), geometry = sfc) # sf
obj
st_dimension(obj)
\end{rcode}
\begin{rout}
Simple feature collection with 3 features and 1 field
Geometry type: GEOMETRY
Dimension:     XY
Bounding box:  xmin: 77.55 ymin: 12.95 xmax: 77.68 ymax: 13.05
Geodetic CRS:  WGS 84
   name                       geometry
1 gauge            POINT (77.59 12.97)
2  road LINESTRING (77.59 12.97, 77...
3  park POLYGON ((77.55 12.95, 77.6...
[1] 0 1 2
\end{rout}

The geometry type of the column is \code{GEOMETRY} because it mixes types. Many functions, including writers for some file formats, require a single type; \code{st\_cast()} converts between types where this is meaningful. The first and last vertices of each ring must coincide: \code{st\_polygon()} refuses an open ring with the error \code{polygons not (all) closed}.

\paragraph{An object read from a file.} The same structure is obtained when data are read with \code{st\_read()}. The North Carolina file contains 100 counties with birth and SIDS counts for 1974--1978 and 1979--1984.

\begin{rcode}
nc <- st_read(system.file("gpkg/nc.gpkg", package = "sf"), quiet = TRUE)
nc[1:3, c("NAME", "BIR74", "SID74")]
class(st_geometry(nc)); class(st_geometry(nc)[[1]])
st_crs(nc)$epsg; st_is_longlat(nc)
\end{rcode}
\begin{rout}
Simple feature collection with 3 features and 3 fields
Geometry type: MULTIPOLYGON
Dimension:     XY
Bounding box:  xmin: -81.741 ymin: 36.234 xmax: -80.435 ymax: 36.59
Geodetic CRS:  NAD27
       NAME BIR74 SID74                           geom
1      Ashe  1091     1 MULTIPOLYGON (((-81.473 36....
2 Alleghany   487     0 MULTIPOLYGON (((-81.24 36.3...
3     Surry  3188     5 MULTIPOLYGON (((-80.456 36....
[1] "sfc_MULTIPOLYGON" "sfc"
[1] "XY"           "MULTIPOLYGON" "sfg"
[1] 4267
[1] TRUE
\end{rout}

The header of the printed object summarizes the properties to check first: the geometry type, the coordinate dimension, the bounding box, and the coordinate reference system. Here, the coordinates are geographic (longitude and latitude) on the North American Datum of 1927 (EPSG:4267), not on WGS~84, and the bounding box is in degrees. Geometries are exchanged with databases and other software as well-known text (WKT, \code{st\_as\_text()}) or well-known binary (WKB, \code{st\_as\_binary()}), both defined by the standard. WKB stores coordinates exactly; WKT is human-readable, but \code{st\_as\_text()} rounds coordinates to the number of significant digits requested (by default \code{getOption("digits")}), so it should not be used to store data.

\paragraph{Behavior under data manipulation.} Because an \code{sf} object is a data frame, subsetting, merging, and the verbs of \pkg{dplyr} work as usual. The geometry column is ``sticky'': selecting columns keeps it (\code{names(nc[, "NAME"])} returns \code{"NAME" "geom"}), and it must be removed explicitly with \code{st\_drop\_geometry()} when an ordinary data frame is needed, for instance before passing data to modeling functions that do not expect list-columns. Summarizing by group (\code{aggregate()} or \code{dplyr::summarise()}) unions the geometries of each group, which is a geometric operation with its own validity requirements.

\subsection{Raster data: SpatRaster and SpatVector in terra}\label{sec:terra}

\paragraph{The grid.} A raster divides a rectangular extent into \code{nrow} $\times$ \code{ncol} cells of constant size (the \emph{resolution}). Cell $(i,j)$ covers $[x_{\min} + (j-1)\Delta x,\; x_{\min} + j\Delta x) \times (y_{\max} - i\Delta y,\; y_{\max} - (i-1)\Delta y]$, so that the grid is fully defined by the extent, the resolution (or dimensions), and the coordinate reference system; rows are counted from the top. In R, the main raster class is \code{SpatRaster} from \pkg{terra} \citep{terra2026}. A \code{SpatRaster} may have several layers, each representing different variables, dates, or spectral bands, sharing the same grid.

\begin{rcode}
library(terra)
elev <- rast(system.file("ex/elev.tif", package = "terra"))
elev
inMemory(elev)
\end{rcode}
\begin{rout}
class       : SpatRaster
size        : 90, 95, 1  (nrow, ncol, nlyr)
resolution  : 0.008333333, 0.008333333  (x, y)
extent      : 5.741667, 6.533333, 49.44167, 50.19167  (xmin, xmax, ymin, ymax)
coord. ref. : lon/lat WGS 84 (EPSG:4326)
source      : elev.tif
name        : elevation
min value   :       141
max value   :       547
[1] FALSE
\end{rout}

\paragraph{Where the values are.} A \code{SpatRaster} is a C++ object that, in general, points to a file. Creating it reads only the metadata; \code{inMemory(elev)} is \code{FALSE}, and cell values are read in blocks as needed. Operations on large rasters are processed in chunks, and results are written to temporary files when they would not fit in memory (Section~\ref{sec:large}). A practical consequence is that a \code{SpatRaster} cannot be stored as an ordinary R object: \code{save()} or \code{base::saveRDS()} keeps only a pointer that is invalid in a new session. With \pkg{terra} loaded, \code{saveRDS()} dispatches to a method that wraps the object first (as \code{wrap()} does), and writing the raster to a file is the safest option for large data.

\paragraph{Continuous and categorical rasters.} Raster datasets are generally classified as continuous or categorical according to the nature of the variable represented by each cell. Continuous rasters contain numerical measurements that vary smoothly over space, such as elevation, temperature, precipitation, pollutant concentrations, or vegetation indices, and support quantitative analyses such as interpolation, smoothing, and regression \citep{hazra2019spatio, hazra2021estimating, cisneros2024spatial, hazra2025efficient}. Categorical rasters store class labels, such as land cover or soil type, and the integer codes have no arithmetic meaning \citep{cisneros2023combined, pakrashi2025approximate}. In \pkg{terra}, a categorical raster is a raster with a level table, set by \code{levels()} and queried by \code{is.factor()} and \code{cats()}. This distinction is not cosmetic: it determines which resampling and aggregation methods are valid (Section~\ref{sec:rasterpitfalls}).

\begin{rcode}
lc <- rast(nrows = 3, ncols = 3, vals = c(1, 1, 2, 2, 3, 3, 1, 2, 3))
levels(lc) <- data.frame(id = 1:3, cover = c("forest", "crop", "urban"))
is.factor(lc)
\end{rcode}
\begin{rout}
[1] TRUE
\end{rout}

\paragraph{Cell size is not always constant.} On a geographic (longitude/latitude) grid, cells have constant angular size but varying area. For the Luxembourg elevation model, \code{cellSize(elev, unit = "km")} ranges from 0.552 to 0.560 km$^2$; over a continent or the globe, the variation is much larger, and unweighted cell means are then biased toward high latitudes.

\paragraph{SpatVector.} \pkg{terra} also has its own vector class, \code{SpatVector}, which is convenient when vector data are used mainly together with rasters. It holds points, lines, or polygons with an attribute table and a coordinate reference system, but it is not a data frame. The Luxembourg cantons used below are read with \code{vect()}.

\subsection{Data cubes: stars}\label{sec:stars}

Many environmental datasets have more than two dimensions: a sequence of monthly fields, a stack of spectral bands, or the output of a climate model with time and vertical level. The \pkg{stars} package \citep{stars2026, PebesmaBivand2023} represents such data as arrays with named dimensions and one or more \emph{attributes} (variables), each dimension carrying its own reference system.

\begin{rcode}
library(stars)
prcp <- read_stars(system.file("nc/bcsd_obs_1999.nc", package = "stars"), quiet = TRUE)
prcp
st_crs(prcp)
\end{rcode}
\begin{rout}
stars object with 3 dimensions and 2 attributes
attribute(s):
              Min. 1st Qu. Median    Mean 3rd Qu.    Max.  NAs
pr [mm/m]  0.59000 56.1400 81.880 101.264  121.07 848.550 7116
tas [C]   -0.42097  8.8989 15.658  15.489   21.78  29.386 7116
dimension(s):
     from to offset  delta refsys                    values x/y
x       1 81    -85  0.125     NA                      NULL [x]
y       1 33   37.1 -0.125     NA                      NULL [y]
time    1 12     NA     NA   Date 1999-01-31,...,1999-12-31
Coordinate Reference System: NA
\end{rout}

The dimension table is the key to the object. The \code{x} and \code{y} dimensions are \emph{regular}: their coordinates are given by an \code{offset} and a \code{delta} (here a $0.125^\circ$ grid starting at $85^\circ$W, with negative \code{delta} for \code{y} because rows run from north to south). The \code{time} dimension is irregular, so its values are stored explicitly. \pkg{stars} also supports \emph{rectilinear} grids, where cell sizes vary along an axis, and \emph{curvilinear} grids, where each cell has its own coordinates, as is common for satellite swaths and regional climate models. Units are carried with the attributes (\code{mm/m} denotes millimeters per month).

\begin{figure}[t]
\centering
\includegraphics[width=\textwidth]{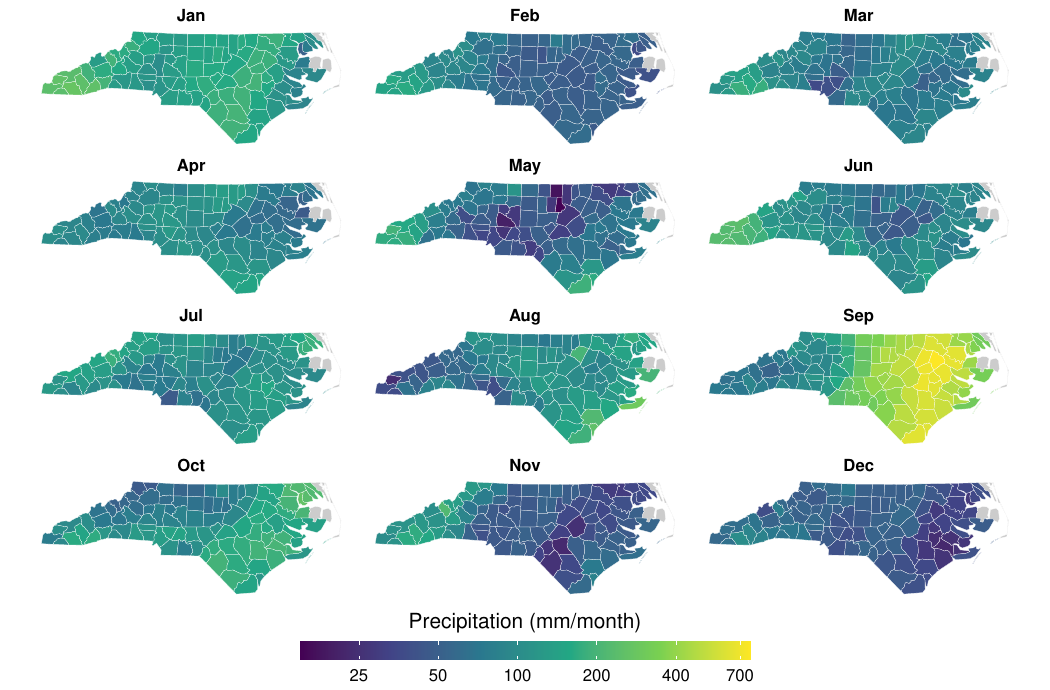}
\caption{A vector data cube: mean monthly precipitation (mm per month, logarithmic color scale) in 1999 for each North Carolina county, obtained by aggregating a gridded \code{stars} cube over county polygons. Gray counties have no value because some of their grid cells are missing (over water) and the mean was computed without \code{na.rm = TRUE}. The September maximum in the east reflects heavy rainfall from Hurricane Floyd.}
\label{fig:cube}
\end{figure}

The output also reveals a common problem: this NetCDF file carries no coordinate reference system (\code{refsys} is \code{NA}). The North Carolina counties, by contrast, are in NAD27, so an attempt to aggregate the cube over them stops with the error \code{st\_crs(x) == st\_crs(y) is not TRUE}. Nor can the counties simply be transformed to match, because the cube has no CRS to transform them to. The file stores its coordinates in degrees but does not name a datum. In this situation, \code{read\_ncdf()} assumes WGS~84 longitude and latitude and says so in a message; we make the same assumption but state it explicitly. On a $0.125^\circ$ grid (about 14~km), the difference between plausible geographic datums is a few tens of meters, which is immaterial here. With the CRS declared, we can aggregate the cube over the counties, which produces a \emph{vector data cube}: an array whose first dimension is a set of polygons (Figure~\ref{fig:cube}).

\begin{rcode}
st_crs(prcp) <- "OGC:CRS84"   # assumed: lon/lat, WGS 84
nc_ll <- st_transform(nc, st_crs(prcp))
vdc   <- aggregate(prcp["pr"], by = nc_ll, FUN = mean)
vdc
\end{rcode}
\begin{rout}
stars object with 2 dimensions and 1 attribute
attribute(s):
            Min. 1st Qu. Median  Mean 3rd Qu.   Max. NAs
pr [mm/m] 15.027  57.283 86.874 110.7  123.87 758.46  36
dimension(s):
     from  to         refsys point
geom    1 100 WGS 84 (CRS84) FALSE
time    1  12           Date    NA
\end{rout}

The 36 missing values (three counties $\times$ 12 months) belong to the coastal counties Currituck, Tyrrell, and Dare. By default, \code{aggregate()} assigns each grid cell to the polygon that contains its center, and each of these counties contains at least one cell that is missing because it lies over water. Since \code{mean()} returns \code{NA} when any input is missing, the whole county becomes missing; with \code{FUN = mean, na.rm = TRUE} all 100 counties receive values. Whether missing cells should be ignored, or instead signal that the data poorly cover a polygon, is a substantive decision that should be made explicitly. Area-weighted alternatives to center-based aggregation are discussed in Section~\ref{sec:rastervector}.

\subsection{Conversions between classes}\label{sec:convert}

Because different packages expect different classes, conversions are routine. For ordinary geometries and attributes, they are lossless and preserve the coordinate reference system; features that a target class cannot represent, such as empty or mixed-type geometries in \pkg{sp}, need care.

\begin{rcode}
nc_v   <- vect(nc)            # sf        -> SpatVector
nc_sf  <- st_as_sf(nc_v)      # SpatVector -> sf
elev_s <- st_as_stars(elev)   # SpatRaster -> stars
elev_r <- rast(elev_s)        # stars     -> SpatRaster
nc_sp  <- as(nc, "Spatial")   # sf        -> sp (legacy code only)
nc_sf2 <- st_as_sf(nc_sp)     # sp        -> sf
\end{rcode}

\section{Coordinate reference systems}\label{sec:crs}

A coordinate reference system (CRS) relates coordinates to locations on the Earth. Every vector or raster object in \pkg{sf}, \pkg{terra}, and \pkg{stars} stores its CRS, and almost every operation that combines two objects requires that their CRSs agree.

\subsection{Ellipsoids, datums, and coordinate systems}

Owing to its rotation, the Earth is slightly flattened at the poles, and an oblate ellipsoid, characterized by its semi-major axis and flattening, is the usual geometric approximation for geodetic work \citep{Snyder1987, HofmannWellenhof2005}. Many reference ellipsoids have been used historically, including Airy 1830, Clarke 1866, and International 1924; modern systems use GRS80 or the practically identical WGS~84 ellipsoid \citep{NIMA2000, Longley2015}. A \emph{geodetic datum} fixes the position and orientation of an ellipsoid relative to the Earth. Regional datums such as NAD27, NAD83, ETRS89, and the Indian Datum 1975 were chosen to fit particular regions, so the same physical location has different coordinates in different datums; the difference between NAD27 and WGS~84 in North Carolina is of the order of tens of meters.

A \emph{geographic} CRS expresses positions as longitude and latitude on a datum. Angular coordinates are well suited to global data, but a degree of longitude shrinks from about 111~km at the equator to zero at the poles. Hence, Euclidean distances and areas computed directly from them are meaningless. A \emph{projected} CRS applies a map projection to obtain planar coordinates, typically in meters. Every projection distorts some aspects of area, shape, distance, and direction (Table~\ref{tab:projections}); the projection should be chosen to preserve the property the analysis depends on over the extent of the study region.

\begin{table}[t]
\caption{Selected projections, the property they preserve, and examples of their EPSG codes.}\label{tab:projections}
\begin{tabular*}{\textwidth}{@{\extracolsep\fill}p{3.6cm}p{3.4cm}p{4.6cm}}
\toprule
Projection & Property preserved & Example CRS \\
\midrule
Transverse Mercator (UTM zones) & local angles (conformal) & EPSG:32643, UTM zone 43N (India, 72--78$^\circ$E) \\
Web Mercator & conformal (spherical approx.) & EPSG:3857, web map tiles \\
Albers equal-area conic & area & ESRI:102003, contiguous USA \\
Lambert azimuthal equal-area & area & EPSG:3035, Europe \\
Lambert conformal conic & local shape & EPSG:32119, North Carolina (m) \\
Azimuthal equidistant & distance from a center & custom, centered on a site \\
\botrule
\end{tabular*}
\end{table}

\subsection{CRS objects in R}

Coordinate reference systems are identified by authority codes, most often from the EPSG registry maintained by the International Association of Oil and Gas Producers (\code{"EPSG:4326"} for WGS~84 longitude/latitude), and are represented internally in the WKT2 format of ISO~19162. Printing \code{st\_crs(nc)} shows the full WKT2 definition, which includes the datum (\code{North American Datum 1927}), the ellipsoid (\code{Clarke 1866}), the angular unit, and the order of the axes. The older ``proj4string'' representation (\code{+proj=longlat +datum=NAD27}) loses information, in particular about datums, and should no longer be used to define a CRS.

\subsection{Pitfall: declaring versus transforming}

Two operations are frequently confused. \code{st\_set\_crs()} (or \code{st\_crs(x) <- }, \code{crs(r) <- } in \pkg{terra}) \emph{declares} the CRS of coordinates that are already correct; it never changes coordinates. \code{st\_transform()} (\code{project()} in \pkg{terra}) \emph{transforms} coordinates from the declared CRS into another one. Data read from text files carry no CRS, and the correct one must be found in the documentation. The two Meuse sampling locations below are in the Dutch national grid (EPSG:28992).

\begin{rcode}
xy  <- data.frame(id = 1:2, E = c(181072, 181025), N = c(333611, 333558))
pts <- st_as_sf(xy, coords = c("E", "N"))
st_crs(pts)
st_coordinates(st_transform(st_set_crs(pts, 28992), 4326))   # correct
pts_bad <- st_set_crs(pts, 4326)                              # wrong declaration
st_transform(pts, 4326)
\end{rcode}
\begin{rout}
Coordinate Reference System: NA
          X      Y
[1,] 5.7585 50.992
[2,] 5.7579 50.991
Error in st_transform.sfc(st_geometry(x), crs, ...) :
  cannot transform sfc object with missing crs
\end{rout}

The wrong declaration \code{pts\_bad} raises no error, although its ``longitudes'' are 181\,072 degrees. Plotting the data, checking that the bounding box is plausible for the declared CRS, and overlaying a known boundary layer are simple and effective checks.

\subsection{Pitfall: layers in different CRSs}

Binary operations in \pkg{sf} refuse to combine layers with different CRSs; the remedy is to transform one layer to the CRS of the other, not to overwrite its CRS.

\begin{rcode}
stations <- st_as_sf(data.frame(id = 1:3, lon = c(-79.0, -80.8, -77.9),
                                lat = c(35.9, 35.2, 34.2)),
                     coords = c("lon", "lat"), crs = 4326)
st_join(stations, nc["NAME"])                                   # NAD27 vs WGS 84
st_join(stations, st_transform(nc["NAME"], st_crs(stations)))$NAME
\end{rcode}
\begin{rout}
Error in st_geos_binop("intersects", x, y, ...) :
  st_crs(x) == st_crs(y) is not TRUE
[1] "Durham"      "Mecklenburg" "New Hanover"
\end{rout}

\pkg{terra} behaves differently: \code{extract()} with a raster and a vector in different CRSs transforms the vector and issues only a warning (\code{transforming vector data to the CRS of the raster}). Both behaviors are reasonable, but users moving between packages should know which one applies. Transformations between datums, such as NAD27 to WGS~84, may be carried out by several candidate pipelines with different accuracies, some of which need grid files; \code{sf\_proj\_pipelines()} lists the candidates, and \code{sf\_proj\_network()} controls whether PROJ may download grids. The accuracy of the result, therefore, depends on the installation, and for sub-meter work, it should be checked.

\subsection{Pitfall: axis order}

The EPSG definition of EPSG:4326 lists latitude before longitude, whereas GeoJSON, most GIS software, and \pkg{sf} use the order $x$ = longitude, $y$ = latitude. \pkg{sf} does not follow the authority order unless asked (\code{st\_axis\_order()} returns \code{FALSE}). The most common error, however, is simpler: passing columns in the wrong order to \code{st\_as\_sf()}.

\begin{rcode}
swapped <- st_as_sf(data.frame(lat = 35.9, lon = -79.0),
                    coords = c("lat", "lon"), crs = 4326)
st_coordinates(swapped)
lengths(st_intersects(swapped, st_transform(nc, 4326)))
\end{rcode}
\begin{rout}
     X   Y
[1,] 35.9 -79
[1] 0
\end{rout}

The point lands in Antarctica, and the only symptom is that it intersects no county. Checking the bounding box after construction immediately catches such errors.

\subsection{Planar versus spherical geometry}\label{sec:s2}

For data with a geographic CRS, \pkg{sf} (since version 1.0) computes predicates, areas, lengths, distances, and buffers on the sphere, using \pkg{s2} \citep{s22026, PebesmaBivand2023}. With projected data, or after \code{sf\_use\_s2(FALSE)}, computations use GEOS in the plane. Spherical computations on geographic coordinates and planar computations in a projection suited to the region give nearly identical results for small regions, but applying planar computations directly to longitude and latitude does not. The differences show up in four respects.

\paragraph{Units.} Distances on the sphere are returned in meters, whereas naive Euclidean distances on longitude/latitude are in ``degrees'', which is not a unit of length.

\begin{rcode}
ral <- st_sfc(st_point(c(-78.64, 35.78)), crs = 4326)   # Raleigh
clt <- st_sfc(st_point(c(-80.84, 35.23)), crs = 4326)   # Charlotte
st_distance(ral, clt)                                    # s2, meters
sqrt(sum((st_coordinates(ral) - st_coordinates(clt))^2)) # 'degrees'
\end{rcode}
\begin{rout}
Units: [m]
       [,1]
[1,] 208317
[1] 2.2677
\end{rout}

With \code{sf\_use\_s2(FALSE)}, \pkg{sf} computes the ellipsoidal distance instead (208\,706~m); the difference of 0.2\% between sphere and ellipsoid is negligible for most statistical purposes, but the difference between meters and degrees is not.

\begin{figure}[t]
\centering
\includegraphics[width=\textwidth]{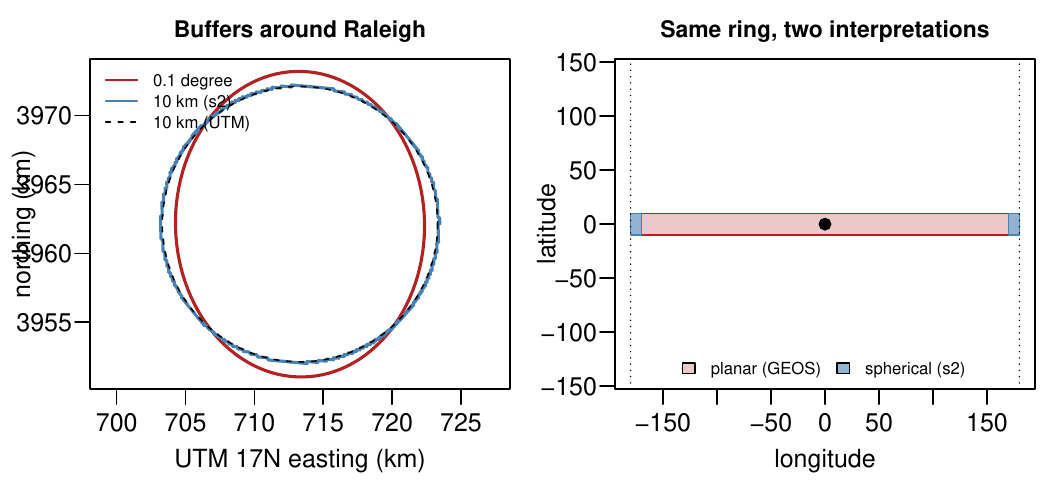}
\caption{Planar versus spherical geometry. Left: buffers around Raleigh, North Carolina, shown in UTM coordinates; a buffer of 0.1 ``degree'' is elliptical on the ground. Right: the same four vertices define a $20^\circ$-wide polygon across the antimeridian on the sphere (blue) and a $340^\circ$-wide polygon in the plane (red); the origin (dot) lies inside only the planar one.}
\label{fig:s2}
\end{figure}

\paragraph{Buffers.} A buffer of ``0.1'' around a point in longitude/latitude, computed in the plane, is a circle in degrees and therefore an ellipse on the ground. At the latitude of Raleigh, its east--west radius is 9.04~km and its north--south radius is 11.09~km (Figure~\ref{fig:s2}, left). A buffer with a distance in meters, computed by \pkg{s2} or after projecting to UTM, is approximately circular. A buffer computed with \pkg{s2} is a polygonal approximation: its area is 318.2~km$^2$, compared with 314.0~km$^2$ for the UTM buffer and $100\pi = 314.2$~km$^2$ for an exact circle.

\paragraph{Edges and the antimeridian.} On the sphere, the edge between two vertices is the shorter great-circle arc; in the plane, it is a straight line in longitude/latitude. A polygon with vertices at longitudes $170^\circ$ and $-170^\circ$ is therefore a $20^\circ$-wide box across the antimeridian for \pkg{s2}, and a $340^\circ$-wide box for GEOS (Figure~\ref{fig:s2}, right).

\begin{rcode}
w <- st_sfc(st_polygon(list(rbind(c(170, -10), c(-170, -10), c(-170, 10),
                                  c(170, 10), c(170, -10)))), crs = 4326)
origin <- st_sfc(st_point(c(0, 0)), crs = 4326)
st_intersects(origin, w, sparse = FALSE)                  # s2
sf_use_s2(FALSE); st_intersects(origin, w, sparse = FALSE); sf_use_s2(TRUE)
st_bbox(w)
\end{rcode}
\begin{rout}
      [,1]
[1,] FALSE
      [,1]
[1,]  TRUE
xmin ymin xmax ymax
-170  -10  170   10
\end{rout}

The bounding box, computed from the coordinates, suggests the planar interpretation even when the spherical one is used; operations based on bounding boxes (cropping, spatial indexing) can therefore be inconsistent with the geometry for data that cross the antimeridian.

\paragraph{Areas.} Spherical area is free of projection distortion. For Wake County, \pkg{s2} gives 2194.4~km$^2$, the Albers equal-area projection 2194.6~km$^2$, and Web Mercator (EPSG:3857) 3342.4~km$^2$. Web Mercator, the projection of most online base maps, should never be used for measurement.

\paragraph{Recommendations.} Verify the CRS immediately after reading data; declare a missing CRS only from documented information; transform all layers to one CRS before combining them; and for distance-based methods such as variograms, kriging, point-process models, and distance-based neighbors, either use a projected CRS appropriate for the region or confirm that the software computes great-circle distances (Section~\ref{sec:geostat}).

\section{Geometric validity and topology}\label{sec:validity}

\subsection{What makes a geometry valid}

The simple features standard \citep{Herring2011} specifies when a polygon is \emph{valid}: its rings must be closed and simple (not self-intersecting), interior rings must lie inside the exterior ring, rings may touch only at isolated points, and the interior must be connected. A multipolygon is valid if its parts are valid and their interiors do not overlap. Data from digitization, format conversion, coordinate rounding, or simplification often violate these rules. Invalid geometries are not merely a formality: area computations can be wrong, and overlay operations can fail.

\begin{rcode}
bowtie   <- st_polygon(list(rbind(c(0,0), c(1,1), c(1,0), c(0,1), c(0,0))))
spike    <- st_polygon(list(rbind(c(0,0), c(2,0), c(2,2), c(1,2), c(1,3),
                                  c(1,2), c(0,2), c(0,0))))
hole_out <- st_polygon(list(rbind(c(0,0), c(1,0), c(1,1), c(0,1), c(0,0)),
                            rbind(c(2,2), c(3,2), c(3,3), c(2,3), c(2,2))))
geoms <- st_sfc(bowtie, spike, hole_out)
st_is_valid(geoms, reason = TRUE)
st_area(bowtie)
sq <- st_polygon(list(rbind(c(0,0), c(1,0), c(1,1), c(0,1), c(0,0))))
st_intersection(st_sfc(bowtie), st_sfc(sq))
\end{rcode}
\begin{rout}
[1] "Self-intersection[0.5 0.5]"   "Self-intersection[1 3]"
[3] "Hole lies outside shell[2 2]"
[1] 0
Error in (function (msg)  :
  TopologyException: side location conflict at 0.5 0.5. This can occur if
  the input geometry is invalid.
\end{rout}

The area of the bowtie is reported as zero, because the signed areas of its two triangles cancel; the intersection with a square fails outright.

\subsection{Repairing geometries}

\begin{figure}[t]
\centering
\includegraphics[width=\textwidth]{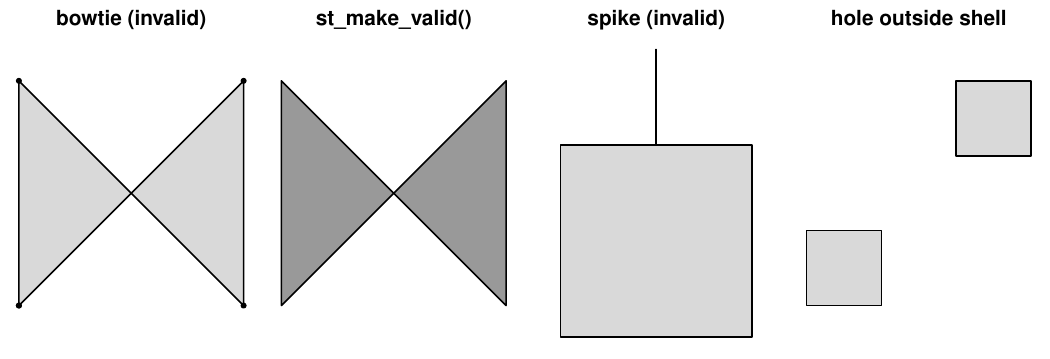}
\caption{Invalid polygons and a repair. From left: a self-intersecting ``bowtie''; its repair by \code{st\_make\_valid()} into a multipolygon of two triangles; a polygon with a spike (a ring that returns along itself); a polygon whose interior ring lies outside its exterior ring.}
\label{fig:validity}
\end{figure}

\code{st\_make\_valid()} repairs invalid geometries using the algorithms in GEOS. Repair may change the geometry type: the bowtie becomes a \code{MULTIPOLYGON} of two triangles (Figure~\ref{fig:validity}), the spike is removed, and the polygon with a hole outside its shell becomes a multipolygon of two squares.

\begin{rcode}
fixed <- st_make_valid(geoms)
st_geometry_type(fixed); st_area(fixed); all(st_is_valid(fixed))
\end{rcode}
\begin{rout}
[1] MULTIPOLYGON POLYGON      MULTIPOLYGON
[1] 0.5 4.0 2.0
[1] TRUE
\end{rout}

Two cautions apply. First, repair is not unique: the repaired polygon with a hole outside its shell now \emph{adds} the area of the ``hole'' to the feature, which is probably not what the data provider intended, and GEOS offers an alternative to the default method (\code{geos\_method = "valid\_linework"} instead of \code{"valid\_structure"}) with different rules. Repaired geometries should be inspected, and type changes handled with \code{st\_cast()} or \code{st\_collection\_extract()}. Second, validity on the sphere is not the same as validity in the plane: \pkg{s2} imposes its own conditions, and geometries that GEOS accepts can be rejected by \pkg{s2}, and conversely. When working with global data in geographic coordinates, \code{st\_is\_valid()} should be run with \pkg{s2} switched on.

\subsection{Topological relations: the DE-9IM}

Spatial predicates such as \code{st\_intersects()}, \code{st\_touches()}, \code{st\_within()}, and \code{st\_contains()} are all special cases of the dimensionally extended nine-intersection model (DE-9IM) of the standard \citep{Herring2011}. For two geometries $a$ and $b$, the DE-9IM records the dimension ($\mathtt{F}$ for empty, $0$, $1$, or $2$) of each intersection between the interior, boundary, and exterior of $a$ and those of $b$, as a string of nine characters. \code{st\_relate()} returns this string and can test it against a pattern in which \code{*} matches anything. For four unit squares $a$, $b$, $c$, and $d$, where $a$ and $b$ share an edge, $a$ and $c$ share only a corner, and $d$ overlaps all three, we obtain:

\begin{rcode}
sq4 <- st_sfc(a, b, cc, d)   # squares a, b, c (cc) and d
st_relate(sq4)
st_relate(sq4, pattern = "F***1****", sparse = FALSE)   # shared edge (rook)
st_relate(sq4, pattern = "F***0****", sparse = FALSE)   # corner only
\end{rcode}
\begin{rout}
     [,1]        [,2]        [,3]        [,4]
[1,] "2FFF1FFF2" "FF2F11212" "FF2F01212" "212101212"
[2,] "FF2F11212" "2FFF1FFF2" "FF2F11212" "212101212"
[3,] "FF2F01212" "FF2F11212" "2FFF1FFF2" "212101212"
[4,] "212101212" "212101212" "212101212" "2FFF1FFF2"
      [,1]  [,2]  [,3]  [,4]
[1,] FALSE  TRUE FALSE FALSE
[2,]  TRUE FALSE  TRUE FALSE
[3,] FALSE  TRUE FALSE FALSE
[4,] FALSE FALSE FALSE FALSE
      [,1]  [,2]  [,3]  [,4]
[1,] FALSE FALSE  TRUE FALSE
[2,] FALSE FALSE FALSE FALSE
[3,]  TRUE FALSE FALSE FALSE
[4,] FALSE FALSE FALSE FALSE
\end{rout}

The fifth character of the pattern is the dimension of the intersection of the two boundaries: 1 for a shared edge and 0 for a shared point. These are exactly the ``rook'' and ``queen-only'' contiguity relations used to construct neighborhood structures for areal models (Section~\ref{sec:areal}). For the North Carolina counties, queen contiguity yields 490 directed links and rook contiguity 462 (\code{spdep::poly2nb()} with \code{queen = TRUE} or \code{FALSE}).

\subsection{Precision and slivers}

Topological predicates are exact, but coordinates are floating-point numbers. Two polygons that ``should'' share an edge but whose coordinates differ by $10^{-9}$ do not touch:

\begin{rcode}
b2 <- st_polygon(list(rbind(c(1 + 1e-9, 0), c(2, 0), c(2, 1),
                            c(1 + 1e-9, 1), c(1 + 1e-9, 0))))
st_touches(st_sfc(a), st_sfc(b2), sparse = FALSE)
st_touches(st_make_valid(st_set_precision(st_sfc(a), 1e6)),
           st_make_valid(st_set_precision(st_sfc(b2), 1e6)), sparse = FALSE)
\end{rcode}
\begin{rout}
     [,1]
[1,] FALSE
     [,1]
[1,] TRUE
\end{rout}

Such near-coincident boundaries are common when layers from different sources are combined, and they produce thin ``sliver'' polygons in overlays and missing links in neighbor lists. Setting a precision (here, rounding to $10^{-6}$ units) before topological operations, or using a distance tolerance (\code{st\_is\_within\_distance()}, or \code{snap} in \code{spdep::poly2nb()}), removes them. The choice of tolerance should reflect the accuracy of the data.

\section{Attributes and geometries}\label{sec:agr}

An attribute value attached to a polygon can mean different things. A soil type or land-use class recorded for a uniform polygon is \emph{constant}: it holds at every location within the polygon. The number of births in a county is an \emph{aggregate} over the county, and is spatially extensive: if the county were split into halves, each half would have fewer births. A county name or identifier is an \emph{identity}: it refers to the whole feature and to no other. \pkg{sf} records this relationship in the \code{agr} attribute (\code{constant}, \code{aggregate}, or \code{identity}; \code{NA} by default) and uses it to warn when a geometric operation may invalidate an attribute.

\begin{rcode}
nc_a <- st_set_agr(nc["BIR74"], "aggregate")
cent <- st_centroid(st_transform(nc_a, 32119))
\end{rcode}
\begin{rout}
Warning message:
st_centroid assumes attributes are constant over geometries
\end{rout}

The warning is appropriate: assigning a county total to its centroid and then treating it as a point observation (for example, in kriging) changes the support of the data, and it is one of the most frequent errors in applied spatial work \citep{GotwayYoung2002}. When an extensive variable must be transferred to a different set of polygons, area-weighted interpolation preserves totals under the assumption that the variable is uniformly distributed within each source polygon:

\begin{rcode}
grid <- st_sf(geometry = st_make_grid(st_transform(nc, 32119), n = c(6, 3)))
bir_grid <- st_interpolate_aw(st_transform(nc["BIR74"], 32119), grid,
                              extensive = TRUE)
c(total_counties = sum(nc$BIR74), total_grid = sum(bir_grid$BIR74))
\end{rcode}
\begin{rout}
total_counties     total_grid
        329962         329962
\end{rout}

For intensive variables (rates, densities, means), \code{extensive = FALSE} returns area-weighted means instead. More refined approaches to change of support, such as model-based disaggregation using covariates, are discussed by \citet{GotwayYoung2002} and \citet{pakrashi2025approximate}.

\section{Further pitfalls: rasters, formats, and large data}\label{sec:pitfalls}

\subsection{Reprojecting rasters}\label{sec:rasterpitfalls}

\begin{figure}[t]
\centering
\includegraphics[width=\textwidth]{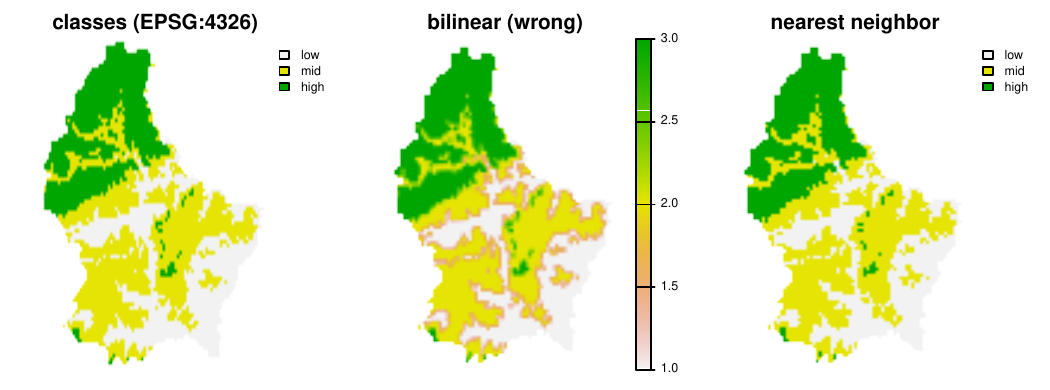}
\caption{Reprojecting a categorical raster from longitude/latitude to UTM zone 31N (Luxembourg straddles zones 31 and 32). Bilinear interpolation (middle) creates intermediate values that are not valid classes; nearest-neighbor resampling (right) preserves the classes.}
\label{fig:reproject}
\end{figure}

Transforming a vector layer moves its vertices. Transforming a raster is a different operation: a new grid is defined in the target CRS, and a value is computed for each new cell by \emph{resampling} the old grid. The method must match the variable type. Bilinear or cubic interpolation is suitable for continuous variables; nearest-neighbor (or modal) resampling is required for categorical variables. Applied to a three-class map \code{lcr} (low, mid, and high elevation) derived from the Luxembourg elevation model, bilinear interpolation produces values such as 1.0005 and 1.0014 along class boundaries, which correspond to no class, and the level table is lost (\code{is.factor()} becomes \code{FALSE}; Figure~\ref{fig:reproject}). Nearest-neighbor resampling preserves the classes.

\begin{rcode}
lc_bil <- project(lcr, "EPSG:32631", method = "bilinear")   # wrong
lc_nn  <- project(lcr, "EPSG:32631", method = "near")       # correct
sort(unique(values(lc_bil, na.rm = TRUE)))[1:4]
sort(unique(values(lc_nn, na.rm = TRUE)))
\end{rcode}
\begin{rout}
[1] 1.0000 1.0005 1.0008 1.0014
[1] 1 2 3
\end{rout}

Each reprojection of a raster also smooths it, so repeated reprojection should be avoided; it is usually preferable to reproject vector data to the CRS of the raster. When several rasters must be aligned, \code{project(x, y)} with a template raster \code{y}, or \code{resample()}, guarantees identical grids.

\subsection{Raster--vector operations}\label{sec:rastervector}

\begin{figure}[t]
\centering
\includegraphics[width=\textwidth]{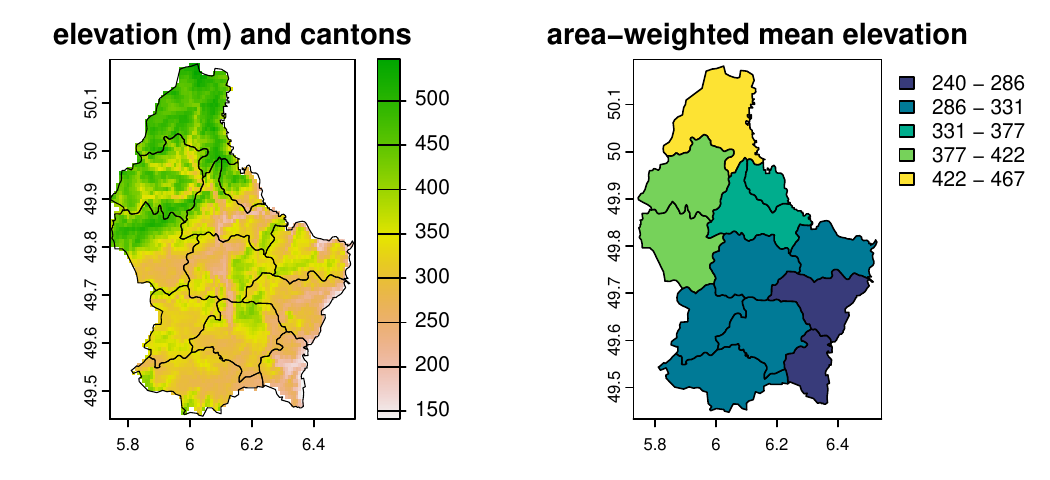}
\caption{Raster--vector operations. Left: a digital elevation model of Luxembourg with canton boundaries. Right: canton means of elevation, computed with area weights.}
\label{fig:rastervector}
\end{figure}

Combining rasters with points or polygons is the most common way to construct covariates. For points, \code{extract()} (\pkg{terra}) and \code{st\_extract()} (\pkg{stars}) return the value of the cell containing each point, or a bilinear interpolation of neighboring cells. For polygons, a cell is by default counted as inside a polygon if its center is inside it. With \code{weights = TRUE} (or \code{exact = TRUE}), \pkg{terra} uses the fraction of each cell covered by the polygon. For the Luxembourg cantons, which are large relative to the cells, the two approaches differ by less than 1.3~m in mean elevation (Figure~\ref{fig:rastervector}); for polygons comparable to the cell size, the differences can be large. A polygon that contains no cell center is handled differently by the two packages: \pkg{terra}'s \code{extract()} still returns the value of the cell in which the polygon lies, whereas center-based aggregation in \pkg{stars} returns \code{NA}.

\begin{rcode}
lux  <- vect(system.file("ex/lux.shp", package = "terra"))
ex   <- extract(elev, lux, fun = mean, na.rm = TRUE)
ex_w <- extract(elev, lux, fun = mean, na.rm = TRUE, weights = TRUE)
head(round(cbind(centers = ex$elevation, weighted = ex_w$elevation), 2), 4)
\end{rcode}
\begin{rout}
     centers weighted
[1,]  467.11   467.39
[2,]  333.86   334.66
[3,]  377.37   377.21
[4,]  373.60   372.31
\end{rout}

Other routine operations are cropping and masking a raster to a polygon (\code{crop()} followed by \code{mask()}), converting polygons to a raster aligned with an existing grid (\code{rasterize()}), and converting a categorical raster to polygons (\code{as.polygons()}). Whenever values are moved between supports (cells to polygons, polygons to points), the attribute--geometry considerations of Section~\ref{sec:agr} apply.

\subsection{File formats}\label{sec:formats}

Through GDAL, \code{st\_read()}/\code{st\_write()}, \code{rast()}/\code{writeRaster()}, and \code{read\_stars()}/\code{write\_stars()} support hundreds of formats with one interface. The choice of format nevertheless matters, because formats differ in what they can store.

The ESRI Shapefile remains common, but it consists of several files (\code{.shp}, \code{.shx}, \code{.dbf}, \code{.prj}), limits files to 2~GB, holds one geometry type per file, has limited support for Unicode and none for date-time values, and truncates attribute names to ten characters. When an object with long column names is written, \pkg{sf} abbreviates the names with only a warning (\code{Field names abbreviated for ESRI Shapefile driver}), so they no longer match the code that created them:

\begin{rcode}
long <- nc[1:2, c("NAME", "BIR74")]
long$birth_count_1974 <- long$BIR74
long$county_name_full <- long$NAME
st_write(long, "long.shp"); names(st_read("long.shp", quiet = TRUE))
st_write(long, "long.gpkg"); names(st_read("long.gpkg", quiet = TRUE))
\end{rcode}
\begin{rout}
[1] "NAME"     "BIR74"    "b__1974"  "cnty_n_"  "geometry"
[1] "NAME"             "BIR74"            "birth_count_1974"
[4] "county_name_full" "geom"
\end{rout}

GeoPackage (\code{.gpkg}), an OGC standard based on SQLite, has none of these limitations, can hold several vector and raster layers in one file, and should be the default for vector data. GeoJSON is convenient for web applications but is defined only for WGS~84 longitude/latitude. For columnar, cloud-friendly storage of large vector data, GeoParquet is increasingly used and is readable through GDAL when GDAL is built with Arrow support. For rasters, GeoTIFF remains the standard; its cloud-optimized variant (COG) allows reading parts of a file over HTTP (GDAL's \code{/vsicurl/} prefix). NetCDF and Zarr are the usual formats for multidimensional data, read by \pkg{stars} and \pkg{terra}. As shown in Section~\ref{sec:stars}, NetCDF files from scientific sources may lack CRS metadata.

Table~\ref{tab:datasources} lists widely used sources of open spatial data. Satellite missions of NASA, ESA, JAXA, and ISRO, administrative agencies \citep{INSPIRE2007}, and volunteered geographic information such as OpenStreetMap \citep{Goodchild2007, Haklay2010, BarringtonLeigh2017} provide data whose quality, resolution, and metadata vary substantially; airborne LiDAR and unmanned aerial vehicles provide very high-resolution data over small areas \citep{Wehr1999, Colomina2014}. Checking the CRS, geometry validity, and attribute definitions of such data, as described above, is as important as acquiring them.

\begin{table}[t]
\caption{Examples of commonly used publicly available spatial data repositories.}\label{tab:datasources}
\begin{tabular*}{\textwidth}{@{\extracolsep\fill}lll}
\toprule
Repository & Primary data & Typical applications \\
\midrule
Natural Earth & political boundaries & thematic mapping \\
OpenStreetMap & roads, buildings, land use & transportation, urban studies \\
US Census TIGER/Line & administrative boundaries & demography, official statistics \\
Copernicus Programme & Earth observation products & environmental monitoring \\
NASA Earthdata & satellite imagery & climate and environmental science \\
NOAA & meteorological and climate data & weather and climate analysis \\
USGS & elevation, hydrography, geology & hydrology, geomorphology \\
\botrule
\end{tabular*}
\end{table}

\subsection{Data that do not fit in memory}\label{sec:large}

The most effective strategy for large data is to read less. For vector data, GDAL can filter rows before they reach R, either by an SQL query or by a spatial filter given as WKT:

\begin{rcode}
gpkg <- system.file("gpkg/nc.gpkg", package = "sf")
big <- st_read(gpkg, quiet = TRUE,
  query = "SELECT NAME, BIR74 FROM \"nc.gpkg\" WHERE BIR74 > 20000")
box <- st_as_text(st_as_sfc(st_bbox(c(xmin = -80, ymin = 35, xmax = -79,
                                      ymax = 36), crs = st_crs(nc))))
sub <- st_read(gpkg, wkt_filter = box, quiet = TRUE)
c(nrow(big), nrow(sub))
\end{rcode}
\begin{rout}
[1]  2 15
\end{rout}

For rasters, \pkg{terra} automatically determines whether an operation can be performed in memory (\code{mem\_info()} reports the estimate); otherwise, it processes the data in blocks and writes the result to a temporary file. Supplying \code{filename=} writes the result directly to a chosen file, and \code{terraOptions()} controls the memory fraction and temporary directory. \pkg{stars} offers \emph{proxy} objects, which hold only metadata and record operations lazily, so that computation happens when the result is plotted or written, at the resolution required:

\begin{rcode}
L7  <- system.file("tif/L7_ETMs.tif", package = "stars")
L7p <- read_stars(L7, proxy = TRUE)
format(object.size(L7p), units = "Kb"); format(object.size(read_stars(L7)), units = "Kb")
ndvi <- st_apply(L7p, c("x", "y"), function(x) (x[4] - x[3]) / (x[4] + x[3]))
class(ndvi)
\end{rcode}
\begin{rout}
[1] "12.4 Kb"
[1] "5770.3 Kb"
[1] "stars_proxy" "stars"
\end{rout}

Beyond a single machine, spatial databases (PostGIS, accessed via \code{st\_read()} with a database connection) and cloud-hosted COG, Zarr, and GeoParquet collections enable analyses in which only the required subset is transferred.

\section{From spatial objects to statistical models}\label{sec:models}

The preparation described above is a means to an end. We now show how correctly prepared objects enter two standard classes of models. The point is not the models themselves, which are described in \citet{Cressie1993}, \citet{Banerjee2015}, and \citet{PebesmaBivand2023}, but the hand-off: which properties of the objects the modeling functions rely on.

\subsection{Areal data: North Carolina SIDS}\label{sec:areal}

Let $Y_i$ be the number of SIDS deaths in county $i$ in 1979--1984, $n_i$ the number of births, and $x_i$ the proportion of non-white births. We first transform the counties to a projected CRS (the North Carolina State Plane system in meters, EPSG:32119), build a queen-contiguity neighbor list from the polygon topology, and test for spatial autocorrelation in the raw rates with Moran's $I$ \citep{Moran1950, BivandWong2018}.

\begin{rcode}
library(spdep)
ncm <- st_transform(nc, 32119)
ncm$rate79 <- 1000 * ncm$SID79 / ncm$BIR79
ncm$nwprop <- ncm$NWBIR79 / ncm$BIR79
nb <- poly2nb(ncm, queen = TRUE)
lw <- nb2listw(nb, style = "W")
moran.test(ncm$rate79, lw)
\end{rcode}
\begin{rout}
Moran I statistic standard deviate = 2.36, p-value = 0.0091
Moran I statistic       Expectation          Variance
        0.1427504        -0.0101010         0.0041859
\end{rout}

The neighbor list, which is the only spatial information the model uses, is derived from the geometries; invalid geometries or precision problems (Section~\ref{sec:validity}) would directly change the model. We then fit the Poisson model
\begin{equation}
Y_i \sim \text{Poisson}(n_i \lambda_i), \qquad \log \lambda_i = \beta_0 + \beta_1 x_i + u_i,
\label{eq:icar}
\end{equation}
in which $u = (u_1,\ldots,u_{100})$ has the intrinsic Gaussian Markov random field (ICAR) density $p(u) \propto \exp\{-\tfrac{\tau}{2}\sum_{i\sim j}(u_i - u_j)^2\}$ with respect to the neighbor structure \citep{Besag1991}. In \pkg{mgcv} \citep{Wood2017} this is a Markov random field smooth (\code{bs = "mrf"}), with $\tau$ estimated by restricted maximum likelihood and the rank reduced to 40; the \pkg{spdep} neighbor list is passed directly after naming its elements.

\begin{rcode}
library(mgcv)
ncm$id  <- factor(ncm$NAME, levels = ncm$NAME)
nb_list <- setNames(lapply(nb, as.integer), ncm$NAME)
fit0 <- gam(SID79 ~ nwprop + offset(log(BIR79)), family = poisson, data = ncm)
fit1 <- gam(SID79 ~ nwprop + s(id, bs = "mrf", xt = list(nb = nb_list), k = 40) +
              offset(log(BIR79)), family = poisson, data = ncm, method = "REML")
\end{rcode}

\begin{figure}[t]
\centering
\includegraphics[width=0.92\textwidth]{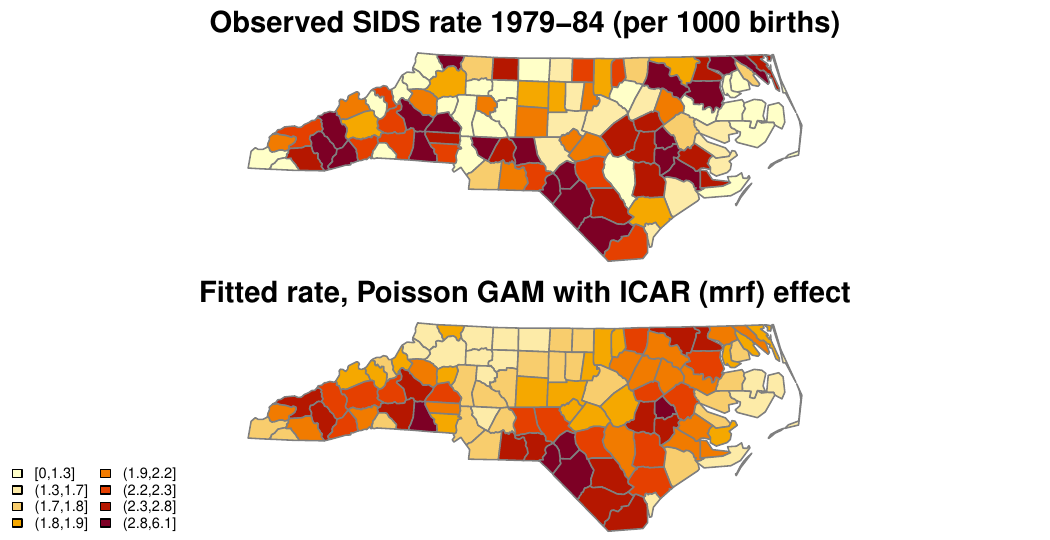}
\caption{SIDS rates per 1000 births in North Carolina counties, 1979--1984. Top: observed. Bottom: fitted by the Poisson model~\eqref{eq:icar} with an ICAR county effect.}
\label{fig:sids}
\end{figure}

The model with the spatial effect has a lower AIC (480.7 against 498.1), the smooth term has 15.6 effective degrees of freedom, and the estimated coefficient of $x_i$ is 0.394 (standard error 0.326). Moran's $I$ of the Pearson residuals decreases from 0.103 without the spatial effect to $-0.098$ with it, indicating that the ICAR term has absorbed the residual spatial dependence. Observed and fitted rates are mapped in Figure~\ref{fig:sids}; the fitted rates are smoothed toward those of neighboring counties. The same neighbor list can be used with \pkg{spdep} and \pkg{spatialreg} for simultaneous and conditional autoregressive models, or with INLA for fully Bayesian versions of model~\eqref{eq:icar} \citep{Rue2009}.

\subsection{Point-referenced data: Meuse zinc}\label{sec:geostat}

The Meuse data contain topsoil heavy-metal concentrations at 155 locations in the floodplain of the river Meuse, with coordinates in the Dutch national grid (EPSG:28992), and a 40~m prediction grid based on the normalized distance to the river. We convert the points to \code{sf}, the grid to \code{stars}, declare the CRS of both, and fit a universal kriging model for $\log(\text{zinc})$ with $\sqrt{\text{dist}}$ as a covariate, using \pkg{gstat} \citep{Pebesma2004, Graler2016}.

\begin{rcode}
library(gstat)
data(meuse, package = "sp"); data(meuse.grid, package = "sp")
meuse_sf <- st_as_sf(meuse, coords = c("x", "y"), crs = 28992)
grid_st  <- st_set_crs(st_as_stars(meuse.grid[, c("x", "y", "dist")],
                                   dims = c("x", "y")), 28992)
v_emp <- variogram(log(zinc) ~ sqrt(dist), meuse_sf)
v_fit <- fit.variogram(v_emp, vgm(0.15, "Sph", 900, 0.05))
v_fit
uk <- krige(log(zinc) ~ sqrt(dist), meuse_sf, grid_st, model = v_fit)
\end{rcode}
\begin{rout}
  model    psill range
1   Nug 0.079821   0.0
2   Sph 0.149060 872.8
\end{rout}

\begin{figure}[t]
\centering
\includegraphics[width=\textwidth]{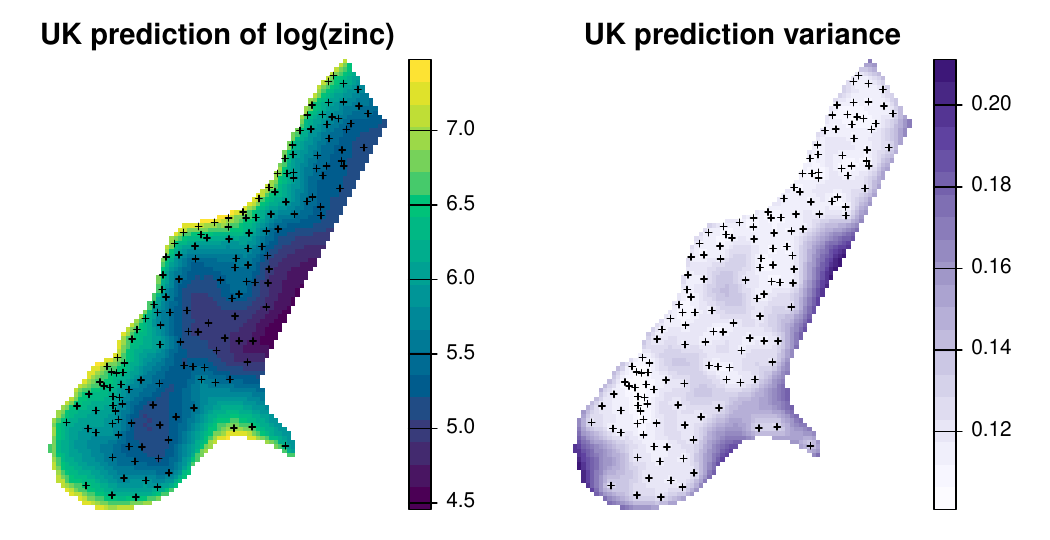}
\caption{Universal kriging of $\log(\text{zinc})$ in the Meuse floodplain with $\sqrt{\text{dist}}$ as covariate. Left: predictions. Right: prediction variances. Crosses mark the observation locations.}
\label{fig:meuse}
\end{figure}

The fitted residual variogram has a nugget of 0.080, a partial sill of 0.149, and a range of 873~m. The covariate must be available at both the observation and the prediction locations: \code{st\_extract(grid\_st["dist"], meuse\_sf)} recovers it at the observation points from the grid (correlation with the recorded values 0.99994), which is how raster covariates are typically attached to point data. The kriging result is again a \code{stars} object, with the predictions and prediction variances as attributes, on the grid supplied (Figure~\ref{fig:meuse}).

The variogram range is expressed in the units of the CRS. Had the data been left in longitude/latitude, \pkg{gstat} would have computed great-circle distances in kilometers (the first three lag distances are then 0.079, 0.164 and 0.267~km), so a starting range of 900 would have been interpreted as 900~km. Mismatched units between the CRS and the initial model parameters can cause variogram fits to fail or converge to implausible values.

\paragraph{Validation.} Leave-one-out cross-validation (\code{krige.cv()}) gives a root mean squared error of 0.375 on the log scale. Because nearby observations are correlated, leave-one-out validation is optimistic for prediction at locations far from the data \citep{Roberts2017}. Using five spatial blocks obtained by $k$-means clustering of the coordinates as folds (\code{nfold = blocks}) increases the root mean squared error to 0.417. The geometry of the objects thus enters both model assessment and model fitting.

\subsection{Further models}

The same objects are used by most other spatial modeling software in R. Point patterns are converted to \pkg{spatstat} objects with \code{as.ppp()}; meshes for the stochastic partial differential equation approach \citep{Lindgren2011} are built from \code{sf} boundaries and fitted with INLA \citep{Rue2009}; spatio-temporal kriging in \pkg{gstat} \citep{Graler2016} now also accepts \code{stars} cubes; and machine-learning predictions are made over \code{SpatRaster} covariate stacks with \code{terra::predict()}. In each case, the checks described in Sections~\ref{sec:crs}--\ref{sec:pitfalls} remain the responsibility of the analyst, since modeling functions generally assume, and do not verify, that coordinates are in sensible units, that geometries are valid, and that attributes refer to the support being modeled.

\section{Discussion and conclusions}\label{sec:conclusion}

The R spatial ecosystem has undergone a remarkable transformation, from a collection of largely independent packages built around \pkg{sp} into a coherent framework built around \pkg{sf}, \pkg{terra}, and \pkg{stars}, with the retirement of \pkg{rgdal}, \pkg{rgeos}, and \pkg{maptools} in 2023 completing the transition. Adopting international standards, such as simple features and WKT2, and linking to GDAL, PROJ, GEOS, and S2 has improved interoperability with GIS software and databases, and spatial objects now behave much like ordinary R data structures.

This convenience has a cost: spatial objects look like data frames and arrays, but they carry properties that ordinary data do not have. Many operations are only correct when those properties are respected. Table~\ref{tab:pitfalls} summarizes the difficulties illustrated in this paper, their symptoms, and their remedies. Most of them produce no error message. We therefore recommend a short routine for every new dataset: print the object and check its geometry type, dimension, bounding box, and CRS; plot it over a known reference layer; check validity (with \pkg{s2} for geographic data); set the attribute--geometry relationship of attributes whose meaning depends on the geometry; and record the versions of the system libraries.

\begin{table}[t]
\caption{Common difficulties with spatial objects in R, their symptoms, and their remedies, with the section in which each is illustrated.}\label{tab:pitfalls}
\footnotesize
\begin{tabular*}{\textwidth}{@{\extracolsep\fill}p{2.9cm}p{3.9cm}p{3.9cm}l}
\toprule
Difficulty & Symptom & Remedy & Sect. \\
\midrule
missing CRS & \code{NA} CRS; transformation error & declare with \code{st\_set\_crs()} from documentation or as a stated assumption & \ref{sec:crs}, \ref{sec:stars} \\
wrongly declared CRS & no error; implausible bounding box & check bounding box; plot over reference layer & \ref{sec:crs} \\
layers in different CRSs & error in \pkg{sf}; warning in \pkg{terra} & \code{st\_transform()}, not \code{st\_set\_crs()} & \ref{sec:crs} \\
swapped coordinates & points in wrong place; empty joins & \code{coords = c("lon", "lat")} & \ref{sec:crs} \\
distances in degrees & meaningless distances, buffers & s2 or projected CRS; check units & \ref{sec:s2} \\
antimeridian & wrong predicates, bounding boxes & s2; avoid bounding-box logic & \ref{sec:s2} \\
Web Mercator for measurement & areas inflated (52\% for Wake County) & equal-area projection or s2 & \ref{sec:s2} \\
invalid geometries & wrong areas; overlay errors & \code{st\_is\_valid()}, \code{st\_make\_valid()}, inspect & \ref{sec:validity} \\
precision, slivers & missing neighbor links & \code{st\_set\_precision()}, snapping & \ref{sec:validity} \\
change of support & aggregates treated as points & \code{agr}; \code{st\_interpolate\_aw()}; models & \ref{sec:agr} \\
categorical raster reprojected bilinearly & non-existent classes & \code{method = "near"} & \ref{sec:rasterpitfalls} \\
missing cells in zonal means & whole polygons become \code{NA} & decide on \code{na.rm = TRUE} explicitly & \ref{sec:stars} \\
small polygons, coarse rasters & missing or biased zonal values & area weights; exact extraction & \ref{sec:rastervector} \\
shapefile limits & abbreviated names, size limit & GeoPackage & \ref{sec:formats} \\
data larger than memory & slow or failing reads & query/\code{wkt\_filter}; \pkg{terra} files; proxies & \ref{sec:large} \\
\botrule
\end{tabular*}
\end{table}

Important challenges remain. Geospatial datasets continue to grow in spatial, temporal, and spectral resolution, and efficient analysis increasingly relies on cloud-hosted data in formats such as COG, Zarr, and GeoParquet, on lazy evaluation, and on out-of-core processing. Spatial statistics is also increasingly combined with machine learning \citep{hazra2025exploring}, in which the issues discussed here, such as changes in support and spatially dependent validation, are easily overlooked. The objects described in this paper provide a common foundation for these developments, as long as their properties are understood and respected.

\backmatter

\bmhead{Acknowledgements}
The author thanks the reviewers of an earlier version of this manuscript, whose comments shaped the present revision, and the developers and maintainers of the R spatial packages discussed here.

\section*{Declarations}

\begin{itemize}
\item \textbf{Funding.} This work was supported by the Indian Institute of Technology Kanpur through an Initiation Grant (grant number IITK/MATH/2021340). The funder had no role in the design of the study, the analyses, the interpretation of the results, or the writing of the manuscript. 
\item \textbf{Competing interests.} The author has no competing interests to declare that are relevant to the content of this article.
\item \textbf{Data availability.} All data used are distributed with the R packages \pkg{sf}, \pkg{terra}, \pkg{stars}, and \pkg{sp}, available from CRAN.
\item \textbf{Code availability.} The R script that reproduces every example, output, and figure (\code{spatial\_objects\_examples.R}) is provided as supplementary material.
\item \textbf{Use of generative AI.} Generative AI tools (OpenAI's ChatGPT and Anthropic's Claude) were used to assist with the organization and language editing for this manuscript. The author takes full responsibility for the content.
\end{itemize}

\begin{appendices}

\section{Computational environment}\label{app:session}

The outputs reported in this paper were produced by the companion script with R \versionR, \pkg{sf} \versionsf, \pkg{terra} \versionterra, \pkg{stars} \versionstars, \pkg{spdep} \versionspdep, \pkg{gstat} \versiongstat, and \pkg{mgcv} \versionmgcv, linked to GEOS \versionGEOS, GDAL \versionGDAL, and PROJ \versionPROJ. Re-running the script with other versions may change the formatting of printed output and, in a few cases, the last digits of numerical results.

\end{appendices}

\bibliography{references}

\end{document}

%% file: versions.tex
\newcommand{\versionR}{4.6.0}
\newcommand{\versionsf}{1.1.1}
\newcommand{\versionterra}{1.9.34}
\newcommand{\versionstars}{0.7.2}
\newcommand{\versionspdep}{1.4.2}
\newcommand{\versiongstat}{2.1.6}
\newcommand{\versionmgcv}{1.9.4}
\newcommand{\versionGEOS}{3.13.0}
\newcommand{\versionGDAL}{3.8.5}
\newcommand{\versionPROJ}{9.5.1}